\documentclass[a4paper, 10pt, twocolumn]{article}
\usepackage[british]{babel}
\usepackage{microtype}
\usepackage{amsmath,amsfonts,amsthm}
\usepackage[svgnames,table]{xcolor}
\definecolor{GammaDarkGreen}{rgb}{0.113,0.278,0.2745}
\definecolor{GammaCharcoal}{rgb}{0.0706, 0.0706, 0.0706}
\definecolor{GammaRed}{HTML}{B71325}
\definecolor{GammaGreen}{HTML}{004846}
\usepackage{booktabs}
\usepackage{lastpage}
\usepackage{graphicx}
\usepackage{enumitem}
\setlist{leftmargin=*,itemsep=0.4ex,parsep=0ex,topsep=0.8ex,partopsep=0ex}
\setlist[itemize]{label=\color{GammaRed}$\triangleright$}
\usepackage{sectsty}
\chapterfont{\normalfont\Large\color{GammaRed}}
\sectionfont{\normalfont\Large\color{GammaRed}}
\subsectionfont{\normalfont\large\color{GammaCharcoal}}
\subsubsectionfont{\normalfont\normalsize\color{GammaGreen}}

\usepackage{subfig}

\usepackage{caption}
\DeclareCaptionLabelFormat{abbrevfig}{\color{GammaRed}Fig.\ #2}
\DeclareCaptionLabelFormat{abbrevtab}{\color{GammaRed}Tab.\ #2}
\usepackage[pdftex]{hyperref}
\pdftrailerid{}
\hypersetup{colorlinks=true,linkcolor=GammaDarkGreen,citecolor=GammaDarkGreen,filecolor=GammaDarkGreen,urlcolor=GammaDarkGreen}

\addto\extrasenglish{%
}

\usepackage{geometry}
\usepackage[utf8]{inputenc}
\usepackage[T1]{fontenc}
\IfFileExists{nimbusmononarrow.sty}{\usepackage{nimbusmononarrow}}{}
\usepackage{tgheros}
\usepackage{sansmath}
\usepackage{fancyhdr}
\usepackage{titling}

\newcommand{\authorstyle}[1]{{\large\color{GammaCharcoal}#1}}
\newcommand{\institution}[1]{{\footnotesize\itshape\color{GammaDarkGreen}#1\/}}
\newcommand{\onbehalf}[1]{{\large\color{GammaCharcoal}#1}}

\pretitle{%
    \noindent
    \begin{minipage}[t]{0.63\textwidth}\vspace{20pt}
        \LARGE\color{GammaRed}
}

\posttitle{%
    \end{minipage}%
    \hfill
    \begin{minipage}[t]{0.33\textwidth}\vspace{-50pt}
        \raggedleft
        \includegraphics[width=\linewidth]{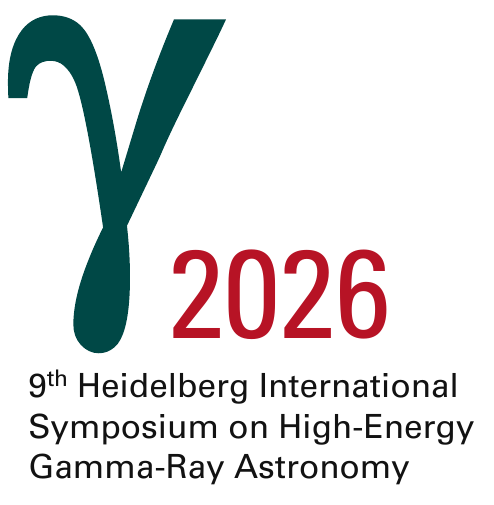}
    \end{minipage}%
}

\preauthor{\color{GammaDarkGreen}}
\postauthor{}
\predate{\begin{flushleft}\large\color{GammaRed}}
\postdate{\par\end{flushleft}}

\usepackage{lettrine}
\usepackage{xstring}
\newcommand{\initial}[1]{\lettrine[lines=2,findent=4pt,nindent=0pt]{\color{GammaRed}\emph{#1}}{}}
\newcommand{\lettrineabstract}[1]{\StrLeft{#1}{1}[\firstletter]\initial{\firstletter}\emph{{\StrGobbleLeft{#1}{1}}}}

\usepackage[backend=bibtex,style=numeric-comp,sorting=none,giveninits=true,citestyle=numeric]{biblatex}
\usepackage[autostyle=true]{csquotes}

\definecolor{myblue}{RGB}{18, 124, 183}
\definecolor{myorange}{RGB}{222, 143, 5}
\definecolor{mypink}{RGB}{251, 175, 228}
\definecolor{mygray}{RGB}{161, 161, 161}
\newcommand{\gpn}{$\gamma$-\textit{PhysNet}}

\title{
    Enhancing Low-Energy Sensitivity in IACTs: A Deep Learning Approach with GammaLearn and LST-1
}

\author{
	\authorstyle{G.~Grolleron\textcolor{GammaDarkGreen}{\textsuperscript{1,*}}, C.~Plard\textcolor{GammaDarkGreen}{\textsuperscript{1}}, M.~Dell'aiera\textcolor{GammaDarkGreen}{\textsuperscript{1}}, T.~François\textcolor{GammaDarkGreen}{\textsuperscript{1}}, V.~Pollet\textcolor{GammaDarkGreen}{\textsuperscript{1}}, J.~Talpaert\textcolor{GammaDarkGreen}{\textsuperscript{1}}, S.~Caroff\textcolor{GammaDarkGreen}{\textsuperscript{1}}, T.~Vuillaume\textcolor{GammaDarkGreen}{\textsuperscript{1}} \onbehalf{on behalf of the CTAO-LST Project}}
	\newline\newline
    {\footnotesize
        \textsuperscript{\color{GammaDarkGreen}1}\institution{Univ. Savoie Mont Blanc, CNRS, Laboratoire d'Annecy de Physique des Particules - IN2P3, 74000 Annecy, France}\\
        \textsuperscript{\color{GammaDarkGreen}*}\institution{Corresponding author}
    }\\
}

\date{}
\newcommand{\website}{\href{https://plan.events.mpg.de/event/543/}{Proceedings of the 9th Heidelberg Gamma-Ray Symposium}}

\begin{document}
\sansmath\maketitle
\thispagestyle{fancy}

\lettrineabstract{The Cherenkov Telescope Array Observatory (CTAO) is the next generation of Imaging Atmospheric Cherenkov Telescopes (IACTs), and its first Large-Sized Telescope (LST-1) is already operating at the Roque de los Muchachos Observatory in La Palma, Spain. Deep learning methods can exploit the full charge and temporal information of the recorded images, instead of a few image-shape parameters, and are therefore particularly promising at the lowest energies accessible to LST-1 (a few tens of GeV), which are key to the study of distant extragalactic sources. We present the first all-sky model of GammaLearn, a deep learning framework dedicated to IACT data analysis, trained on Monte Carlo simulations covering all pointing positions up to 70 degrees in zenith, with a reconstruction performed in the camera frame. Applied to about 34~hours of LST-1 observations of the Crab Nebula, it improves the sensitivity by a factor of 1 to 3 with respect to the standard Random Forest analysis between 30~GeV and 6~TeV, with the largest gain around 80~GeV, together with a clearly better signal-to-background ratio.}

\section{Introduction}

The observation of very-high-energy (VHE) gamma rays has made remarkable progress over the past decades, driven by the success of ground-based Imaging Atmospheric Cherenkov Telescope (IACT) arrays. Building upon this legacy, the Cherenkov Telescope Array Observatory (CTAO) will deliver a sensitivity improvement of a factor of five to ten, depending on the energy, enabling unprecedented investigations of non-thermal phenomena across the Universe. Operating at the La Palma site since 2019, the first Large-Sized Telescope (LST-1) provides an early glimpse into the scientific potential of CTAO, and has already demonstrated excellent performance on transients and challenging sources.

IACTs detect VHE gamma rays by recording the Cherenkov light produced by extended air showers (EAS) in the atmosphere. From the camera images, the primary particle type (gamma or hadron), its energy and its arrival direction must be reconstructed; after cuts on these discriminating variables, the events are binned to build the science products (sky maps, spectra, light curves). The standard reconstruction pipeline of LST-1, \texttt{lstchain}~\cite{lstchain_adass_2020}, relies on Hillas parameters~\cite{1985ICRC....3..445H} extracted from calibrated and \textit{cleaned} camera images, which are fed to Random Forest (RF) algorithms trained on Monte Carlo (MC) simulations. The robustness of this approach has been established with extensive observations of the Crab Nebula~\cite{2023ApJ...956...80A}.

\begin{figure}[t]
    \centering
    \includegraphics[width=\linewidth]{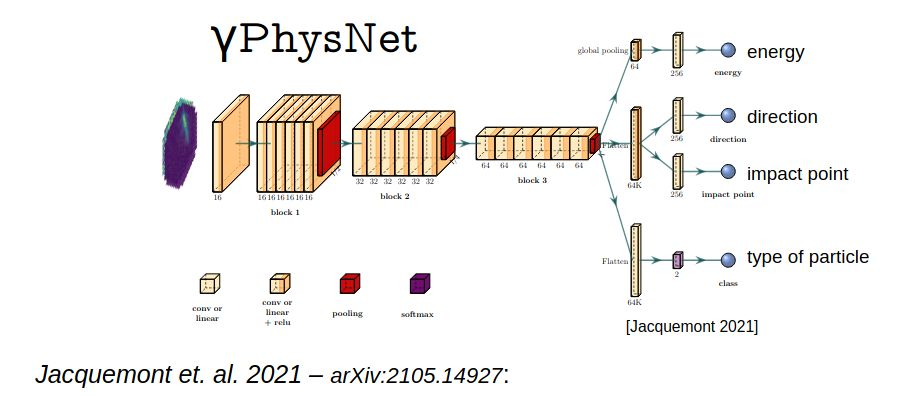}
    \caption{Architecture of the \gpn~multi-task network used in \textsc{GammaLearn}~\cite{jacquemont:hal-03043188}.}
    \label{fig:architecture}
\end{figure}

To further push the reconstruction capabilities of LST-1, deep learning (DL) methods have been investigated~\cite{2021arXiv210804130V}. We use the \textsc{GammaLearn} framework~\cite{Jacquemont:2019pw} and its \gpn~convolutional neural network (CNN)~\cite{jacquemont:hal-03043188}, which performs a multi-task reconstruction of the energy, direction, impact point and particle type (\autoref{fig:architecture}). For each triggered event, the network ingests two images: the integrated charge (in photo-electrons) and the time of the signal maximum per pixel. A major hurdle in applying DL to IACT data is the discrepancy between MC simulations and real observations, strongly influenced by the Night Sky Background (NSB). We explored Unsupervised Domain Adaptation techniques~\cite{10.1145/3617233.3617279} and showed that closely matching MC simulations to real data was still the best option~\cite{Grolleron:2025Wb}.

After a first validation with a model trained on MC simulations at a single zenith angle of 20 degrees~\cite{Grolleron:2025Wb}, we showed in~\cite{Grolleron:2026Moriond} that \gpn~models trained on all-sky MC simulations at zenith angles below 38 degrees, with NSB injected at various levels, generalize properly and outperform the standard RF analysis on 6~hours of Crab Nebula data. In this proceeding, we present an update of these performances. In \autoref{sec:mc_data}, we summarize the data reduction and the treatment of the MC/data discrepancies. In \autoref{sec:model}, we describe the new all-sky model. In \autoref{sec:perf}, we evaluate its performance on about 34~hours of Crab Nebula observations, through the sensitivity and the $\theta^2$ distributions at optimized cuts.

\section{Data reduction and MC/data discrepancies\label{sec:mc_data}}

\begin{figure}[t]
    \centering
    \includegraphics[width=\linewidth]{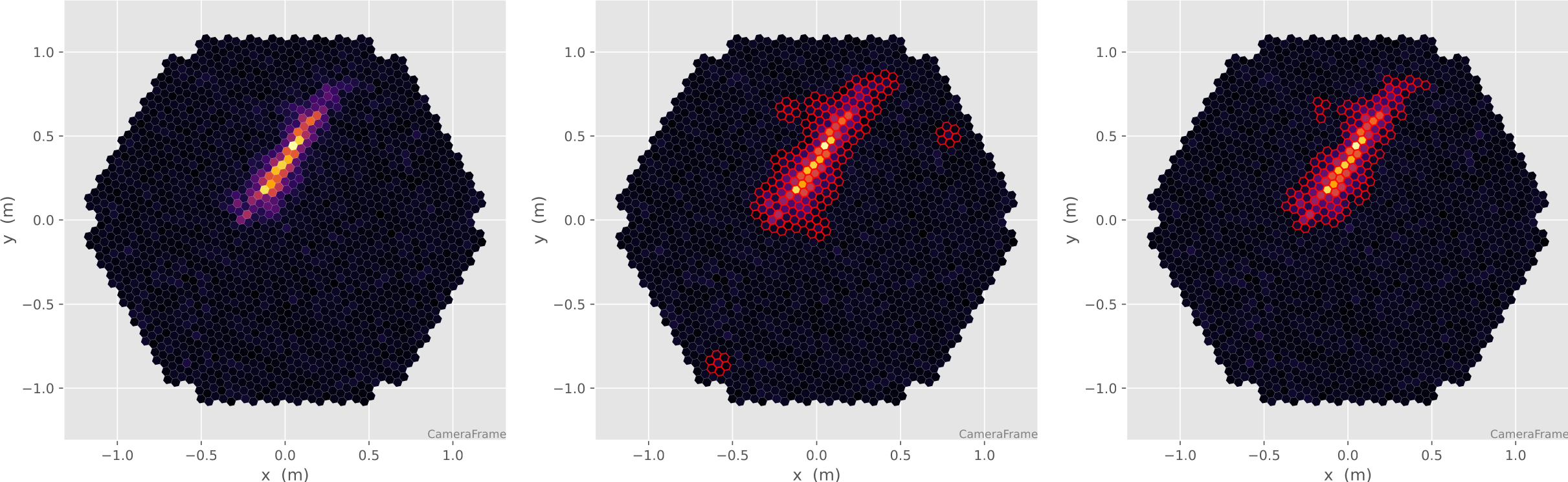}
    \caption{Charge image of an LST-1 event at three levels of data reduction: all pixels (\textit{left}), DVR (\textit{center}) and DVR + \textit{cleaning} (\textit{right}).}
    \label{fig:data_reduction}
\end{figure}

To reduce the amount of data stored permanently, an efficient data volume reduction (DVR) is requested by CTAO. It removes the pixels which likely contain little or no Cherenkov light, and the algorithm used here is the one implemented in \texttt{lstchain}~\cite{lstchain_code}. Moreover, to improve the signal-to-noise ratio and mitigate the NSB, the RF reconstruction is usually coupled with an image \textit{cleaning} (tailcuts)~\cite{2023ApJ...956...80A}. \autoref{fig:data_reduction} illustrates the effect of DVR and \textit{cleaning} on a real event: the number of retained pixels decreases drastically. Studies on MC simulations have shown that applying CNNs to DVR or \textit{cleaned} images reduces their reconstruction performance~\cite{2025arXiv250207643F}.

However, on real data the picture is different. The discrepancies between MC simulations and real data increase with the number of retained pixels, showing that noise-dominated pixels are not accurately modeled in the simulations. Since CNN-based analyses are sensitive to both the charge and time distributions~\cite{Grolleron:2025Wb}, these discrepancies are critical. The NSB level of the simulations is therefore tuned to match the observations~\cite{2021arXiv210804130V}. For the time images, two differences remain between real data and MC: the distributions are not centered on the same value, and their widths differ. Since the absolute time depends on the data acquisition system and carries no physical information, we use relative times, obtained by centering each event on the average time of its three brightest pixels, and we clip the times between 4 and 25~ns. Finally, a random Gaussian smearing is applied to the times during training, to prevent \gpn~from learning MC-specific features absent in real data.

Using these corrections, we compared in~\cite{Grolleron:2026Moriond} models trained on full, DVR and \textit{cleaned} images. The DVR format gave the best and most stable performance, while the full-image model was limited by the residual mismatch of the noise-dominated pixels. In the following, only models trained on DVR images are considered.

\section{The all-sky \gpn~model\label{sec:model}}

With respect to~\cite{Grolleron:2026Moriond}, the training of the new models has been improved in three ways:
\begin{itemize}
    \item The MC simulations cover all pointing positions with zenith angles up to 70~degrees, relying on the generalization capacity of the CNN to interpolate between the simulated pointings.
    \item The number of simulated showers used for training is twice as large, increasing the statistics, in particular at low energy.
    \item The direction is now reconstructed in the camera frame instead of the sky frame. This reduces the dependence of the training on the pointing position, and thus the systematic effects in the training.
\end{itemize}
As before, NSB is injected at various levels in the simulations to cover dark observation conditions, and the time preprocessing of \autoref{sec:mc_data} is applied. Note that, while the model covers zenith angles up to 70~degrees, its performance above 35~degrees has so far been validated on MC simulations only; the validation on real data presented below is restricted to zenith angles below 35~degrees.

\section{Performance on LST-1 observations of the Crab Nebula\label{sec:perf}}

\subsection{Sensitivity}

To assess the performance of \gpn~on real data, we use the Crab Nebula sample of the LST-1 performance paper~\cite{2023ApJ...956...80A}, consisting of about 34~hours of good-quality data at zenith angles between 0 and 35~degrees. The sensitivity is computed directly from real data (not from simulations), using the same algorithm as in~\cite{2023ApJ...956...80A}: in each energy bin, the cuts on gammaness and on $\theta$ (the angular distance to the source) are optimized on odd events to maximize the detection, and applied to even events, and vice versa~\cite{crab_sensitivity_code}. The same procedure is applied to the RF and \gpn~reconstructions.

\begin{figure}[t]
    \centering
    \includegraphics[width=\linewidth]{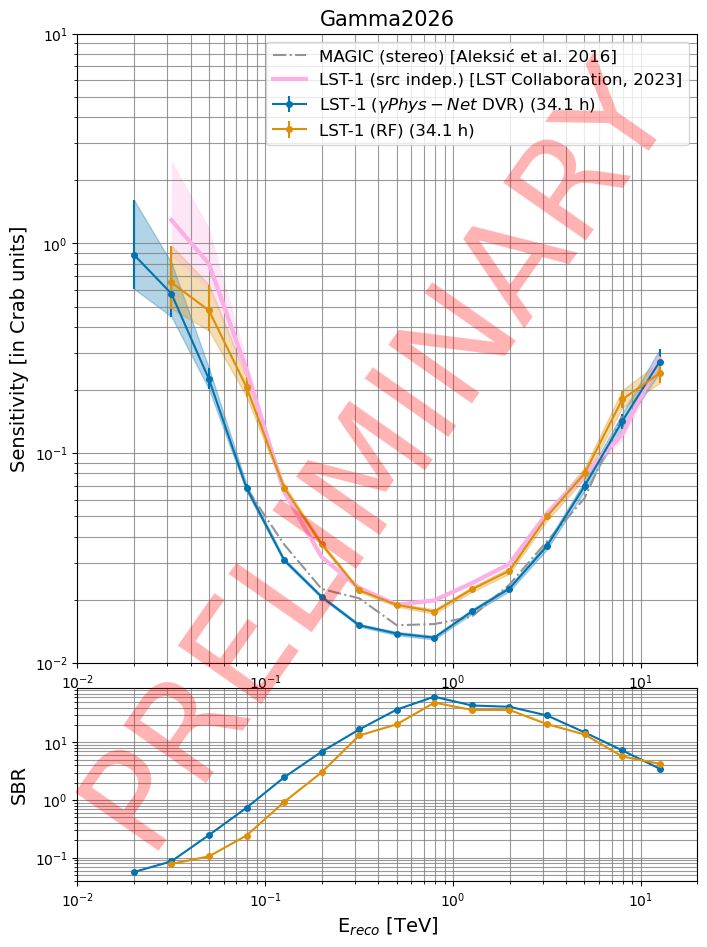}
    \caption{\textit{Top}: sensitivity in Crab units for 34.1~h of LST-1 observations of the Crab Nebula, for \gpn-DVR (\textcolor{myblue}{blue}) and RF (\textcolor{myorange}{orange}), compared with MAGIC~\cite{2016APh....72...76A} (\textcolor{mygray}{dashed gray}) and the LST-1 performance paper~\cite{2023ApJ...956...80A} (\textcolor{mypink}{pink}). \textit{Bottom}: signal-to-background ratio (SBR) at the optimized cuts.}
    \label{fig:sensitivity}
\end{figure}

The resulting sensitivity curves are shown in \autoref{fig:sensitivity}. The results can be summarized as follows:
\begin{itemize}
    \item \gpn~improves the sensitivity by a factor of 1 to 3, depending on the energy, between 30~GeV and 6~TeV, the largest improvement (a factor of about 3) being reached around 80~GeV;
    \item above 6~TeV, \gpn~and RF have the same performance;
    \item the signal-to-background ratio (SBR, lower panel) at the optimized cuts is clearly better for \gpn~at low energies.
\end{itemize}
Compared with~\cite{Grolleron:2026Moriond}, the camera-frame reconstruction and the larger MC statistics both contribute to improving the sensitivity. The better SBR is particularly promising, since the analysis of LST-1 data at low energies is dominated by systematic errors on the background estimation: a reduction of these systematic errors is therefore expected.

\subsection{Detection at optimized cuts}

\begin{figure*}[t]
    \centering
    \includegraphics[width=0.75\textwidth]{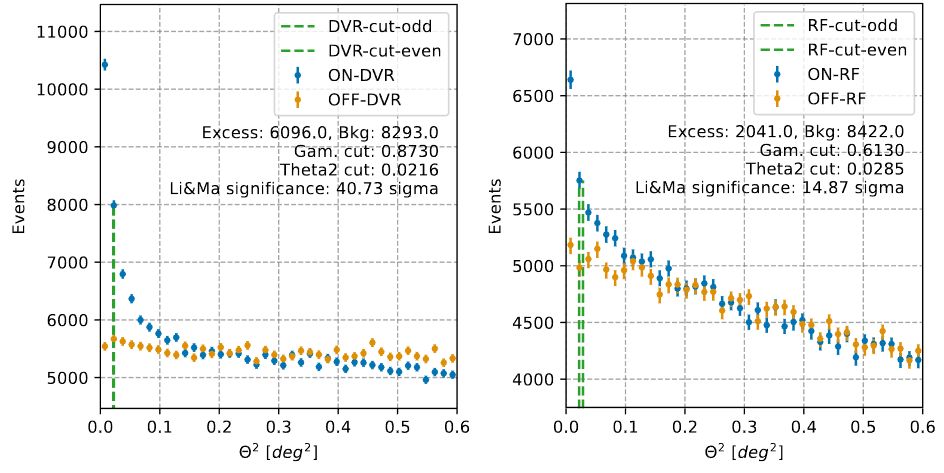}
    \caption{$\theta^2$ distributions of the ON (\textcolor{myblue}{blue}) and OFF (\textcolor{myorange}{orange}) regions for the Crab Nebula between 80 and 110~GeV, at optimized cuts, for \gpn-DVR (\textit{left}) and RF (\textit{right}). The green dashed lines show the $\theta^2$ cuts optimized on odd and even events.}
    \label{fig:theta2}
\end{figure*}

\autoref{fig:theta2} shows the $\theta^2$ distributions of the Crab Nebula between 80 and 110~GeV for both reconstructions, at the cuts optimized for the sensitivity. With \gpn, an excess of 6096 events is obtained over a background of 8293 events (gammaness cut 0.873, $\theta^2$ cut 0.0216~deg$^2$), corresponding to a significance of 40.7$\sigma$ and an SBR of 73\%. With RF, an excess of 2041 events is obtained over a similar background of 8422 events (gammaness cut 0.613, $\theta^2$ cut 0.0285~deg$^2$), corresponding to 14.9$\sigma$ and an SBR of 24\%. In general, at optimized cuts, the background rates of both methods are similar, but the excess rate is much higher with \gpn, which results in a much better SBR.

\section{Conclusion}

We presented the first all-sky \gpn~model of \textsc{GammaLearn}, trained on MC simulations covering all pointing positions up to 70~degrees in zenith, with twice the statistics of our previous work and a reconstruction in the camera frame. Applied to about 34~hours of LST-1 observations of the Crab Nebula, it improves the sensitivity of LST-1 by a factor of 1 to 3 between 30~GeV and 6~TeV with respect to the standard RF analysis, with a gain of about 3 around 80~GeV. The $\theta^2$ distributions at low energy show that this gain comes from a much better background rejection, leading to a three times higher signal-to-background ratio at 80--110~GeV. Low-energy analyses should therefore be less dominated by systematic errors. The performance at zenith angles above 35~degrees, validated so far on MC simulations only, remains to be confirmed with real data. A dedicated performance paper is in preparation, and \gpn~is now being applied to extragalactic studies with LST-1.

\section*{Acknowledgments}
{\scriptsize
This project is supported by the facilities offered by the Univ. Savoie Mont Blanc - CNRS/IN2P3 MUST computing center.
This project was granted access to the HPC resources of IDRIS under the allocation 2020-AD011011577 made by GENCI.
This project is supported by the computing and data processing resources from the CNRS/IN2P3 Computing Center (Lyon - France).
We gratefully acknowledge the support of the NVIDIA Corporation with the donation of one NVIDIA P6000 GPU for this research.
We gratefully acknowledge financial support from the agencies and organizations listed here: \href{https://www.ctao.org/for-scientists/library/acknowledgments/}{https://www.ctao.org/for-scientists/library/acknowledgments/}.
The CTAO-LST collaboration gratefully acknowledges financial support from the agencies and organizations listed here: \href{https://lst.iac.es/collaboration/acknowledgments}{https://lst.iac.es/collaboration/acknowledgments}.
This project has received funding from the Fondation Université Savoie Mont-Blanc.
This project has received funding from the European Union's Horizon 2020 research and innovation programme under grant agreements No 653477 and No 824064.
This project has received funding from the European Union Horizon Programme call INFRAEOSC-03-2020 - Grant Agreement No 101017536.
The author acknowledges the support of the French Agence Nationale de la Recherche (ANR) under reference ANR-23-CE31-0021 (DIRECTA).
}

\printbibliography[title={References}]

@misc{Grolleron:2025Wb,
  author = {Grolleron, Guillaume and others},
  title  = {{Evaluating the scientific potential and performance of GammaLearn on LST-1 observations}},
  note   = {Proceedings of the 39th International Cosmic Ray Conference (ICRC 2025)},
  year   = {2025},
}

@misc{Grolleron:2026Moriond,
  author = {Grolleron, Guillaume and Plard, Cyann and Dell'aiera, Micha{\"e}l and Fran{\c{c}}ois, Tom and Pollet, Vincent and Talpaert, Jean and Caroff, Sami and Vuillaume, Thomas},
  title  = {{Deep Learning for Cherenkov Astronomy: Performance of GammaLearn on LST-1}},
  note   = {Proceedings of the 60th Rencontres de Moriond, Very High Energy Phenomena in the Universe (VHEPU) session},
  year   = {2026},
}

@article{2025arXiv250207643F,
  author  = {Fran{\c{c}}ois, T. and Talpaert, J. and Vuillaume, T.},
  title   = {{To clean or not to clean? Influence of pixel removal on event reconstruction using deep learning in CTAO}},
  journal = {arXiv e-prints},
  year    = {2025},
  eprint  = {2502.07643},
  archivePrefix = {arXiv},
  primaryClass  = {astro-ph.IM},
  doi     = {10.48550/arXiv.2502.07643},
}

@inproceedings{1985ICRC....3..445H,
  author    = {Hillas, A. M.},
  title     = {{Cerenkov Light Images of EAS Produced by Primary Gamma Rays and by Nuclei}},
  booktitle = {19th International Cosmic Ray Conference (ICRC 1985)},
  volume    = {3},
  pages     = {445},
  year      = {1985},
}

@misc{Jacquemont:2019pw,
  author = {Jacquemont, M. and others},
  title  = {{GammaLearn: A Deep Learning Framework for IACT Data}},
  year   = {2019},
  note   = {\url{https://gammalearn.pages.in2p3.fr/pages/}},
}

@inproceedings{jacquemont:hal-03043188,
  author    = {Jacquemont, Mika{\"e}l and Vuillaume, Thomas and Benoit, Alexandre and Maurin, Gilles and Lambert, Patrick},
  title     = {{Multi-Task Architecture with Attention for Imaging Atmospheric Cherenkov Telescope Data Analysis}},
  booktitle = {VISAPP 2021},
  year      = {2021},
  eprint    = {2105.14927},
  archivePrefix = {arXiv},
}

@inproceedings{lstchain_adass_2020,
  author    = {L\'opez-Coto, Rub\'en and others},
  title     = {{lstchain: An Analysis Pipeline for LST-1, the First Prototype Large-Sized Telescope of CTA}},
  booktitle = {Astronomical Data Analysis Software and Systems XXX},
  year      = {2022},
}

@inproceedings{10.1145/3617233.3617279,
  author    = {Dell'aiera, Micha{\"e}l and others},
  title     = {{Deep unsupervised domain adaptation applied to the Cherenkov Telescope Array Large-Sized Telescope}},
  booktitle = {Proceedings of the 20th International Conference on Content-based Multimedia Indexing},
  doi       = {10.1145/3617233.3617279},
  year      = {2023},
}

@misc{2021arXiv210804130V,
  author = {Vuillaume, Thomas and others},
  title  = {{Analysis of the Cherenkov Telescope Array first Large-Sized Telescope real data using convolutional neural networks}},
  eprint = {2108.04130},
  archivePrefix = {arXiv},
  year   = {2021},
}

@article{2023ApJ...956...80A,
  author  = {{LST Collaboration}},
  title   = {{Observations of the Crab Nebula and Pulsar with the Large-sized Telescope Prototype of the Cherenkov Telescope Array}},
  journal = {The Astrophysical Journal},
  volume  = {956},
  pages   = {80},
  eprint  = {2306.12960},
  archivePrefix = {arXiv},
  year    = {2023},
}

@article{2016APh....72...76A,
  author  = {Aleksi{\'c}, J. and others},
  title   = {{The major upgrade of the MAGIC telescopes, Part II: A performance study using observations of the Crab Nebula}},
  journal = {Astroparticle Physics},
  volume  = {72},
  pages   = {76--94},
  doi     = {10.1016/j.astropartphys.2015.02.005},
  year    = {2016},
}

@software{lstchain_code,
  author = {{CTAO-LST Project}},
  title  = {{cta-lstchain}},
  note   = {Data volume reduction implemented in \url{https://github.com/cta-observatory/cta-lstchain}},
  year   = {2026},
}

@misc{crab_sensitivity_code,
  title = {{Crab sensitivity computation code}},
  note  = {\url{https://crab-sensitivity-d064f4.pages.in2p3.fr}},
  year  = {2026},
}

\end{document}